\documentclass[journal]{IEEEtran}
\usepackage{ifpdf}
\usepackage{url}
\ifpdf
\else
\fi
\usepackage{acro}
\usepackage{cite}
\usepackage{balance}
\usepackage{bm,comment,color}

\ifCLASSINFOpdf
  \usepackage[pdftex]{graphicx}
  \graphicspath{{../pdf/}{../jpeg/}}
  \DeclareGraphicsExtensions{.pdf,.jpeg,.png}
\else
  \usepackage[dvips]{graphicx}
  \graphicspath{{../eps/}}
  \DeclareGraphicsExtensions{.eps}
\fi
\usepackage{array}
\usepackage{amsfonts} 
\usepackage{amssymb}
\usepackage{units}
\usepackage{multirow}
\usepackage{comment}

\usepackage{bbm}

\usepackage{color}

\usepackage{standalone}

\usepackage{pgfplots}
\usepackage{tikz}
\usetikzlibrary{calc}
\makeatletter
\newcommand{\gettikzxy}[3]{%
  \tikz@scan@one@point\pgfutil@firstofone#1\relax
  \edef#2{\the\pgf@x}%
  \edef#3{\the\pgf@y}%
}
\usetikzlibrary{spy,backgrounds}
\pgfplotsset{compat=newest}
\usetikzlibrary{plotmarks}
\usetikzlibrary{arrows.meta}
\usepgfplotslibrary{patchplots}
\usepackage{grffile}
\newlength\fheight 
\newlength\fwidth 
\usepgfplotslibrary{fillbetween}

\usepackage{tabu,longtable}

\ifCLASSOPTIONcompsoc
 \usepackage[caption=false,font=normalsize,labelfont=sf,textfont=sf]{subfig}
\else
 \usepackage[caption=false,font=footnotesize]{subfig}
\fi
\usepackage{stfloats}
\usepackage[hidelinks]{hyperref}
\usepackage{xcolor}
\include{macros}

\usepackage{graphicx}      

\usepackage{booktabs}

\usepackage{amsthm}

\usepackage{dsfont}
\usepackage{algorithm}
\usepackage{algorithmic}
\usepackage{amsmath}
\usepackage{bm}

\usepackage{caption}
\usepackage{subcaption}
\begin{document} 
\bstctlcite{IEEEexample:BSTcontrol}

\title{JEPA-Loc: Learning to Track with Fewer Wireless Resources via World Models}

\author{
Guangjin Pan, \IEEEmembership{Member, IEEE}, Zhiqiang Yuan, \IEEEmembership{Member, IEEE},  Minjie Tang, \IEEEmembership{Member, IEEE}, \\ Lu Bai, \IEEEmembership{Member, IEEE}, Jeongwan Kang, \IEEEmembership{Member, IEEE},
Henk Wymeersch, \IEEEmembership{Fellow, IEEE}
}

\maketitle

\begin{abstract}
Continuous user equipment (UE) tracking is required by many location-based services in 5G and 6G networks, but transmitting the positioning reference signal (PRS) in every slot occupies a large amount of time-frequency resources. This raises the question of how to allocate the PRS across base stations (BSs) and slots to track the UE with fewer resources. We study this problem where a central controller decides in each slot how many subcarriers each BS uses for the PRS, with the goal of minimizing a weighted sum of the PRS cost and the tracking error. We formulate it as a partially observable Markov decision process and decompose it into an estimation subproblem and a policy optimization subproblem. Since the UE mobility and the site-specific channel are unknown, we propose JEPA-Loc, which learns a world model based on the joint embedding predictive architecture (JEPA).
The world model keeps a latent belief state of the UE, from which the position and the tracking error are predicted. The allocation policy is then trained by proximal policy optimization on trajectories imagined by the world model. Ray-tracing simulations show that JEPA-Loc achieves lower tracking errors than the baseline trackers across all considered PRS sizes and requires fewer PRS resources to achieve the same tracking accuracy.
\end{abstract}

\IEEEpeerreviewmaketitle
\acresetall 

\section{Introduction} 
\label{sec:intro}
Accurate and continuous positioning is a key capability of fifth-generation (5G) and future sixth-generation (6G) networks, supporting applications such as autonomous driving, industrial automation, and location-aware communications~\cite{Pan2026AIdriven,italiano2024tutorial}. In 5G, downlink positioning relies on positioning reference signals (PRSs) transmitted by the base stations (BSs), from which the user equipment (UE) measures the channel and the location management function (LMF) computes the position~\cite{italiano2024tutorial}. The bandwidth of the PRS largely determines the achievable accuracy, because a wider bandwidth yields a finer delay resolution and thus a better ability to resolve multipath. However, the time--frequency resources occupied by the PRS cannot be used for data transmission. When a mobile UE is tracked continuously, transmitting wideband PRSs from all BSs in every slot wastes a large amount of resources, especially in regions where a few line-of-sight (LoS) BSs already provide sufficient accuracy. Conversely, transmitting too few PRSs causes the position uncertainty to grow with the UE movement and may eventually lead to loss of track. Deciding \emph{when}, \emph{at which BSs}, and \emph{with how many resources} to transmit the PRS is therefore a fundamental trade-off between resource consumption and tracking accuracy.

Resource allocation for positioning is a classical problem that has been extensively studied from a model-based perspective. Based on the position error bound (PEB) and the Fisher information, power and bandwidth allocation schemes have been developed to minimize the localization error under resource constraints~\cite{shen2010fundamental,kakkavas2021power,koivisto2017joint}. These works provide valuable insights, but they typically consider a static UE and a single snapshot, and they rely on simplified channel models in which the information contributed by a measurement can be computed in closed form. In tracking, the problem becomes a sequential decision problem, since the measurement acquired in the current slot also reduces the uncertainty in future slots. This connects PRS allocation to
sensor scheduling and active sensing, which are naturally formulated as partially observable Markov decision processes (POMDPs). Classical solutions to such problems evaluate candidate actions with a Bayesian filter, e.g., the Kalman filter (KF)~\cite{zheng2025radio} or the particle
filter~\cite{liao2025cooperative}, which again requires an explicit
mobility model and an explicit measurement likelihood. For example, the authors in~\cite{zheng2025radio} reduce the pilot overhead of CSI tracking by embedding a learned radio map into a switching KF. However, the relation between the UE position and the channel is determined by site-specific blockage, reflection, and diffraction. Under complex multipath and non-line-of-sight (NLoS) conditions, an accurate PEB is difficult to obtain~\cite{Cai2026Mapaided}. Moreover, the UE mobility is constrained by the street layout and changes
abruptly at intersections, which cannot be described accurately by simple motion models. These issues make model-based allocation hard to apply in realistic environments.

Data-driven positioning provides an alternative. Deep learning models trained on channel state information (CSI) have achieved high accuracy in multipath-rich environments without explicit channel models~\cite{Pan2026AIdriven}, and recent foundation models pretrained on large-scale CSI further improve generalization across tasks and configurations~\cite{pan2025large, Pan2026RALWLM, chu2026omniloc}. However, these methods treat the measurement configuration, such as the bandwidth, as a given input and focus on estimating the position from it. They do not address how, when, and with how many resources the measurements should be acquired.

To address this limitation, the controller needs a model that can predict the consequences of candidate measurement actions on future tracking performance. Such models are known as world models, which enable planning or policy learning in imagination~\cite{hafner2019dream}. Early world models reconstruct future observations, which forces them to model every detail of the input. The joint embedding predictive architecture
(JEPA)~\cite{assran2023self} instead predicts the future in a learned representation space. It has been successful in self-supervised learning from images~\cite{assran2023self} and has recently been used to build action-conditioned world models for robot planning~\cite{assran2025vjepa}. In wireless communications, JEPA has been used for tasks such as positioning, beam prediction, and signal classification~\cite{zheng2026jepa,chen2026wireless,chu2026wirelessjepa}. Moreover, the authors of~\cite{Chaaya2025learning} applied JEPA to learn the latent dynamics of CSI conditioned on the user velocity, and identified resource allocation and scheduling as promising future directions. Recently, LocDreamer~\cite{wang2026locdreamer} applied a world model to anchor scheduling for indoor tracking. It assumes range measurements and learns the world model by reconstructing them, so that prior knowledge of the observation model is required. In each step, it selects a fixed number of anchors to maximize the measurement likelihood, without considering the resource cost. In contrast, we consider tracking from wireless channel measurements, learn the world model in a latent space without reconstructing the channel, and explicitly consider the trade-off between resource consumption and tracking accuracy.

In this paper, we revisit the classical problem of resource allocation for positioning and tracking~\cite{shen2010fundamental,kakkavas2021power, koivisto2017joint,zheng2025radio,liao2025cooperative} and propose a new solution based on JEPA world models. Specifically, we consider PRS allocation for tracking a mobile UE served by multiple BSs. In each slot, a central controller selects for every BS the number of PRS subcarriers, including the option of not transmitting, to minimize a weighted sum of the PRS cost and the tracking error. We formulate this problem as a POMDP. Unlike the Markov decision process (MDP), a POMDP requires the controller to infer the underlying UE state from partial observations that depend on the allocation decisions. To address this challenge, we develop a JEPA world model that maintains a latent belief state of the UE position in a predict-then-update manner. The world model is trained by predicting future belief states in the latent space, and it is equipped with a position decoder and an error predictor, which together form a learned tracker and a learned model of its performance. The allocation policy is then optimized purely in the latent imagination of the world model, without access to the true channel or mobility models.
The main contributions of this paper are summarized as follows.
\begin{itemize}
    \item We formulate PRS allocation for UE tracking as a POMDP and propose a JEPA-based framework, i.e., JEPA-Loc, for joint UE tracking and PRS allocation. The core idea is to learn a world model that not only maintains a latent belief state for UE tracking but also predicts future tracking performance under candidate PRS allocation sequences, thereby enabling policy optimization in latent imagination. The learned tracker and allocation policy form a closed loop during online operation.

    \item To implement JEPA-Loc, we divide the problem into an estimation subproblem and a policy optimization subproblem. For the former, we develop a site-specific world model that learns from offline trajectories and maintains a latent belief state in a predict-then-update manner. The measurement encoder supports channel frequency response (CFR) measurements with different bandwidths from an arbitrary subset of BSs and fuses them conditioned on the predicted belief state. A dedicated error predictor is introduced to estimate the expected tracking error from predicted belief states. For the latter, we optimize the PRS allocation policy using proximal policy optimization (PPO) in latent imagination, without transmitting PRSs or accessing the true UE positions. Since the world model is independent of the trade-off weight, different cost-accuracy trade-offs can be achieved by retraining only the lightweight policy, which requires a single forward pass per slot during online operation.

  \item Ray-tracing simulations show that JEPA-Loc outperforms the neural network (NN)-based and multiple signal classification (MUSIC)-based trackers under all considered fixed allocations. For example, with $20$ subcarriers per BS, it reduces the tracking error by $22\%$ and $88\%$, respectively. For PRS allocation, JEPA-Loc achieves a tracking error of $0.21$\,m with about $31\%$ fewer subcarriers than the NN tracker with PPO. It also achieves almost the same overall cost as 4-step model predictive control (MPC) while reducing the allocation runtime by $97\%$.
\end{itemize}

The rest of this paper is organized as follows. Section~\ref{sec:system} presents the system model
and the problem formulation. Section~\ref{sec:method} describes the JEPA world model, its training,
and the policy optimization in latent imagination. Section~\ref{sec:results} provides the numerical
results, and Section~\ref{sec:conclusion} concludes the paper.

\section{System Model}
\label{sec:system}

\begin{figure*}[t]
    \centering
    \begin{tikzpicture}
    \node (image) [anchor=south west, inner sep=0pt]
    {\includegraphics[width=0.7\linewidth]{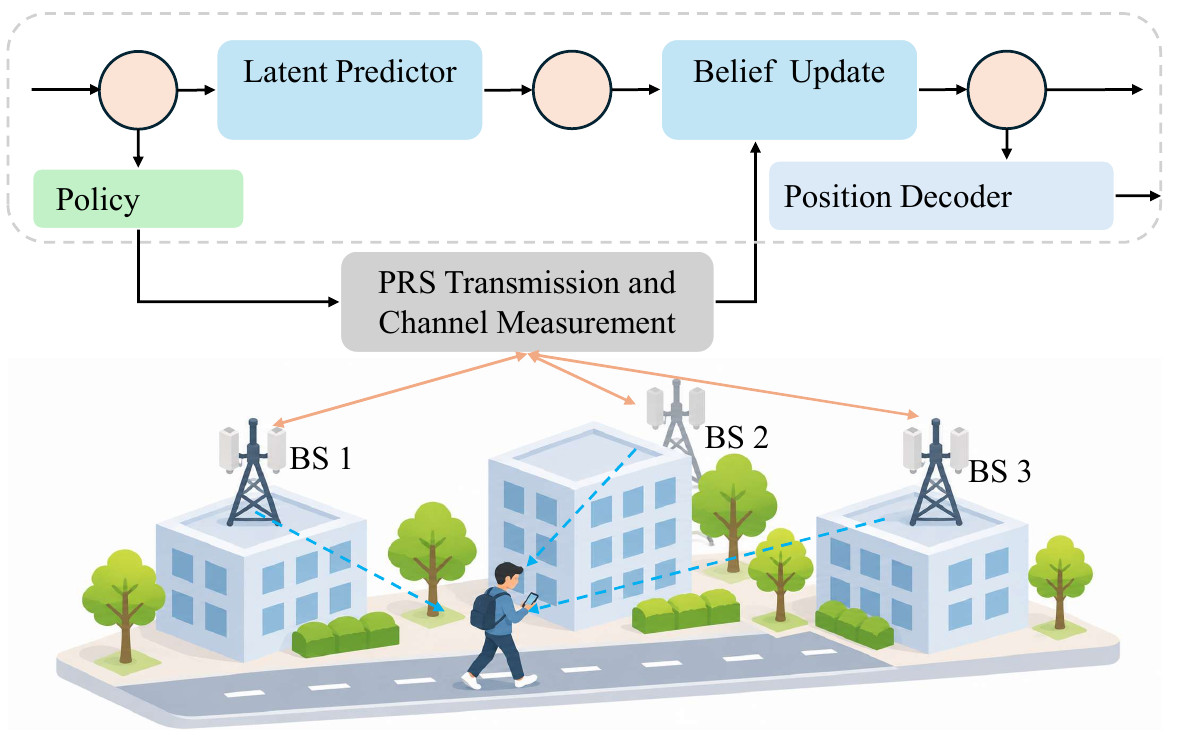}};
    \gettikzxy{(image.north east)}{\ix}{\iy};

    \node at (0.16 *\ix,0.726*\iy)[anchor=center]
    {{\small $\pi_{\bm{\theta}}(\cdot)$}};

    \node at (0.304*\ix,0.849*\iy)[anchor=center]
    {{\small $f_{\bm{\phi}_\mathrm{P}}(\cdot)$}};

    \node at (0.673*\ix,0.849*\iy)[anchor=center]
    {{\small $f_{\bm{\phi}_\mathrm{U}}(\cdot)$}};

    \node at (0.894*\ix,0.725*\iy)[anchor=center]
    {{\small $f_{\bm{\phi}_\mathrm{E}}(\cdot)$}};

    \node at (0.120*\ix,0.874*\iy)[anchor=center]
    {{\scriptsize $\bm{z}_{t-1}$}};

    \node at (0.486*\ix,0.874*\iy)[anchor=center]
    {{\scriptsize $\bm{z}_{t|t-1}$}};

    \node at (0.851*\ix,0.874*\iy)[anchor=center]
    {{\scriptsize $\bm{z}_t$}};

    \node at (0.205*\ix,0.590*\iy)[anchor=south]
    {{\small $\bm{k}_t$}};

    \node at (0.643*\ix,0.615*\iy)[anchor=west]
    {{\small $\bm{o}_t$}};

    \node at (0.965*\ix,0.735*\iy)[anchor=south]
    {{\small $\hat{\bm{p}}_t$}};

    \node at (0.310*\ix,0.452*\iy)[anchor=south]
    {{\small $k_{1,t}$}};

    \node at (0.520*\ix,0.440*\iy)[anchor=south]
    {{\small $k_{2,t}$}};

    \node at (0.680*\ix,0.450*\iy)[anchor=south]
    {{\small $k_{3,t}$}};

    \node at (0.420*\ix,0.715*\iy)[anchor=center]
    {{\small \textbf{JEPA-Loc}}};

    \node at (0.435*\ix,0.045*\iy)[anchor=center]
    {{\small UE}};

    \end{tikzpicture}
    \vspace{-2mm}
    \caption{Overview of JEPA-Loc for online closed-loop
    UE tracking and adaptive PRS allocation.}
    \label{fig:framework}
\end{figure*}

We consider downlink positioning of a single-antenna mobile UE in an urban street canyon, served by $N^{\mathrm{BS}}$ base stations (BSs) indexed by $\mathcal{B}=\{1,\dots,N^{\mathrm{BS}}\}$. In this work, we focus on the single-UE scenario and leave the extension to multi-UE scenarios with shared PRS resources for future work.
Time is divided into slots of duration $\Delta t$, indexed by $t\in\{1,\dots,T\}$, where $T$ is the number of slots over which the UE is tracked. In each slot, every BS may transmit a PRS, whose bandwidth, i.e., the number of allocated subcarriers, is determined by a central controller. The objective of the controller is to spend as few subcarriers on the PRS as possible while keeping the UE position estimate accurate. For simplicity, we abstract the practical 5G NR PRS configuration, which employs comb-based subcarrier patterns over multiple OFDM symbols, and focus on the number of allocated subcarriers as the resource allocation variable. Fig.~\ref{fig:framework} illustrates the considered system scenario and the closed-loop interaction between UE tracking and PRS resource allocation.

\subsection{Network Deployment and OFDM Numerology}
BS $b\in\mathcal{B}$ is located at $\bm{q}_b$ and is equipped with a uniform linear array (ULA) of $N_\mathrm{t}$ antennas with half-wavelength spacing. The system operates at carrier frequency $f_\mathrm{c}$ and adopts orthogonal frequency-division multiplexing (OFDM) with subcarrier spacing $\Delta f$.

In slot $t$, the controller selects for each BS $b$ an action $k_{b,t}$ from the set $\mathcal{K}=\big\{N^{\mathrm{sc}}_1,\,N^{\mathrm{sc}}_2,\,\dots,\,N^{\mathrm{sc}}_M\big\}$, where
$N^{\mathrm{sc}}_m$ denotes the number of subcarriers used for PRS transmission under the $m$-th option, and $N^{\mathrm{sc}}_1<N^{\mathrm{sc}}_2<\dots<N^{\mathrm{sc}}_M$, with
$N^{\mathrm{sc}}_1=0$ indicating that no PRS is transmitted and thus no measurement is performed, and $N^{\mathrm{sc}}_M$ being the maximum number of available subcarriers. The bandwidth of a PRS with $k_{b,t}$ subcarriers is $W(k_{b,t})=k_{b,t}\Delta f$. We assume that different BSs transmit their PRSs over mutually orthogonal time--frequency resources, e.g., different OFDM symbols within the same slot, so that the PRSs of different BSs do not interfere with each other.\footnote{In 5G NR, PRSs typically employ comb-based subcarrier patterns spanning multiple OFDM symbols. In this work, we abstract such a design by assuming contiguous subcarrier allocation and a fixed number of OFDM symbols, allowing us to focus on the dynamic allocation of frequency-domain resources.}

\subsection{Channel and Measurement Model}
Let $\bm{p}_t\in\mathbb{R}^2$ denote the UE position in slot $t$. 
The downlink channel from BS $b$ to the UE on subcarrier $n$ in slot $t$ is modeled via the CFR as
\begin{equation}
  \bm{h}_{b,t}[n]=
  \sum_{\ell=1}^{L_{b,t}}\beta_{b,t,\ell}\,
  \bm{a}(\theta_{b,t,\ell})\,
  e^{-j2\pi n\Delta f\,\tau_{b,t,\ell}}
  \in\mathbb{C}^{N_\mathrm{t}},
  \label{eq:channel}
\end{equation}
where $L_{b,t}$ is the number of multipath components, and $\beta_{b,t,\ell}\in\mathbb{C}$, $\theta_{b,t,\ell}$, and $\tau_{b,t,\ell}$ denote the complex gain, angle of departure (AoD), and propagation delay of the $\ell$-th path, respectively, all of which are jointly determined by the location of BS $b$ and the UE position $\bm{p}_t$ for a given propagation environment. 
The ULA steering vector for a given AoD $\theta$ is
\begin{equation}
  \bm{a}(\theta)=\Big[1,\,e^{-j\frac{2\pi d}{\lambda_\mathrm{c}}\sin\theta},
  \,\dots,\,e^{-j\frac{2\pi d}{\lambda_\mathrm{c}}(N_\mathrm{t}-1)\sin\theta}\Big]^{\mathsf{T}},
\end{equation}
where $\lambda_\mathrm{c}=c/f_\mathrm{c}$ is the carrier wavelength, $c$ is the speed of light, and $d=\lambda_\mathrm{c}/2$ is the antenna spacing.

Assuming a fixed transmit power $P_\mathrm{tx}$ per subcarrier and per antenna port, the noisy CFR measurement after pilot-based channel estimation is modeled as
$\tilde{\bm{h}}_{b,t}[n]=\bm{h}_{b,t}[n]+\bm{n}_{b,t}[n]$,
where $\bm{n}_{b,t}[n]\sim
\mathcal{CN}(\bm{0},\sigma^2\bm{I}_{N_\mathrm{t}})$ denotes the equivalent additive white Gaussian noise (AWGN), with $\sigma^2=N_0\Delta f/P_\mathrm{tx}$, and $N_0$ is the effective receiver noise power spectral density. The receiver noise power per subcarrier, $N_0\Delta f$, is fixed across all BSs and time slots, while the received signal power varies with the UE position and propagation conditions, resulting in different signal-to-noise ratios (SNRs).

By aggregating the noisy CFR measurements over the subcarriers occupied by the PRS, we obtain the CFR measurement of BS $b$ in slot $t$ for $k_{b,t}>0$ as
\begin{equation}
  \bm{H}_b(\bm{p}_t,k_{b,t})\triangleq
  \big[
  \tilde{\bm{h}}_{b,t}[n_0],\,
  \tilde{\bm{h}}_{b,t}[n_0+1],\,\dots,\,
  \tilde{\bm{h}}_{b,t}[n_0+k_{b,t}-1]
  \big]
  \in\mathbb{C}^{N_\mathrm{t}\times k_{b,t}},
  \label{eq:measurement}
\end{equation}
where $n_0=(N^{\mathrm{sc}}_M-k_{b,t})/2$ is the index of the first occupied subcarrier, so that the PRS occupies the $k_{b,t}$ central subcarriers.

Let $\gamma_b(\bm{p}_t)$ denote the average per-subcarrier, per-antenna SNR of BS $b$ at position $\bm{p}_t$,
evaluated over all available subcarriers as
$\gamma_b(\bm{p}_t)=
\frac{\sum_{n=0}^{N^{\mathrm{sc}}_M-1}
\|\bm{h}_{b,t}[n]\|_2^2}
{N^{\mathrm{sc}}_M N_\mathrm{t}\sigma^2}$.
If $\gamma_b(\bm{p}_t)<\gamma_\mathrm{th}$, the PRS of BS $b$ cannot be detected under the assumed threshold-based detection model, indicating that the UE is outside the effective PRS coverage of BS $b$ and no CFR measurement is available.
We collect the indicator
$m_{b,t}=\mathds{1}\{k_{b,t}>0\}\,\mathds{1}\{\gamma_b(\bm{p}_t)\ge\gamma_\mathrm{th}\}$ of a valid measurement.

\subsection{Mobility Model}
The UE moves along the streets, and its position evolves according to a Markov mobility model~\cite{camp2002survey}, with the transition probability given by
\begin{equation}
  \bm{p}_t\sim p(\bm{p}_t\mid\bm{p}_{t-1}),
  \label{eq:mobility}
\end{equation}
which is unknown to the controller.\footnote{
The mobility model depends on the actual UE type (e.g., 
pedestrian, cyclist, or vehicle) and its mobility characteristics. 
The world model should be trained on trajectories with similar 
mobility characteristics to those encountered during deployment.} The initial UE position 
$\bm{p}_0$ can be any feasible position within the considered 
environment and is also unknown to the controller. Therefore, the LMF in 5G networks needs to track the UE movement and allocate the PRS resources of the BSs according to its confidence in the UE position estimate, so as to keep the positioning accurate with minimal resource consumption.

\subsection{Problem Formulation}
\label{sec:problem}
We formulate the PRS allocation problem as a POMDP with state space $\mathcal{P}$, action space $\mathcal{A}$, and observation space $\Omega$, which are defined as follows together with the state transition, the observation, and the cost.
\begin{itemize}
    \item \emph{State $\mathcal{P}$:} The hidden state in slot $t$ is the UE position
$\bm{p}_t\in\mathcal{P}$, where $\mathcal{P}\subset\mathbb{R}^2$ is the walkable street area. It evolves according to the transition probability $p(\bm{p}_t\mid\bm{p}_{t-1})$ in~\eqref{eq:mobility}, independently of the measurement actions.
    
    \item \emph{Action $\mathcal{A}$:} The action is the joint PRS allocation
$\bm{k}_t=[k_{1,t},\dots,k_{N^{\mathrm{BS}},t}]^{\mathsf{T}}\in\mathcal{A}$, where
$\mathcal{A}\triangleq\mathcal{K}^{N^{\mathrm{BS}}}$ contains $M^{N^{\mathrm{BS}}}$ joint actions.

    \item \emph{Observation $\Omega$:} After the PRSs are transmitted by the BSs, the UE performs channel measurements and reports the results to the controller, which obtains the observation
\begin{equation}
  \bm{o}_t=\big\{\bm{H}_b(\bm{p}_t,k_{b,t})\,\big|\,b\in\mathcal{B},\ m_{b,t}=1\big\}\in\Omega,
  \label{eq:obs}
\end{equation}
i.e., the CFR measurements of the BSs whose PRSs are transmitted and detected. The conditional distribution of $\bm{o}_t$ is denoted by $p(\bm{o}_t\mid\bm{p}_t,\bm{k}_t)$.

\end{itemize}

Let $\mathcal{I}_t=\{\bm{k}_1,\bm{o}_1,\dots,\bm{k}_t,\bm{o}_t\}$ denote
the information available to the controller at the end of slot $t$. At the beginning of slot $t$,
the controller draws the action $\bm{k}_t\sim\pi_{\bm{\theta}}(\cdot\mid\mathcal{I}_{t-1})$ from a
policy $\pi_{\bm{\theta}}$ parameterized by $\bm{\theta}$. At the end of slot $t$, it produces the
position estimate $\hat{\bm{p}}_t=f_{\bm{\phi}}(\mathcal{I}_t)$ with an estimator $f_{\bm{\phi}}$
parameterized by $\bm{\phi}$.
The PRS cost in slot $t$ is defined as the total number of allocated subcarriers\footnote{We assume a fixed number of OFDM symbols for each PRS transmission, such that the time-frequency resource cost is proportional to the number of allocated subcarriers.},
i.e.,  $c(\bm{k}_t)=\sum_{b\in\mathcal{B}}k_{b,t}$,
and the tracking error is defined as the Euclidean distance between the estimated and true UE
positions, i.e.,
$ e_t=\big\|\hat{\bm{p}}_t-\bm{p}_t\big\|_2$.
To balance the PRS cost and the tracking accuracy, the per-slot cost is defined as
\begin{equation}
  j_t=c(\bm{k}_t)+\omega\,e_t,
  \label{eq:stage_cost}
\end{equation}
where $\omega>0$ is a weight that controls the trade-off between
resource consumption and tracking accuracy. A larger $\omega$ penalizes the tracking error more heavily and thus leads to more frequent and wider-band PRS transmissions. The problem is then formulated as
\begin{equation}
\begin{aligned}
    \min_{\bm{\theta},\,\bm{\phi}}\quad
    & J(\bm{\theta},\bm{\phi})
    \triangleq
    \limsup_{T\to\infty}
    \frac{1}{T}
    \mathbb{E}\left[\sum_{t=1}^{T} j_t\right] \\
    \text{s.t.}\quad
    & \bm{p}_t\sim p(\bm{p}_t\mid\bm{p}_{t-1}),\\
    & \bm{o}_t\sim p(\bm{o}_t\mid\bm{p}_t,\bm{k}_t),\\
    & \bm{k}_t\sim\pi_{\bm{\theta}}
      (\cdot\mid\mathcal{I}_{t-1}),\\
    & \hat{\bm{p}}_t=f_{\bm{\phi}}(\mathcal{I}_t),
\end{aligned}
\label{eq:P1}
\end{equation}
where the expectation is taken over the initial UE position, the state transitions, the observations, and the actions sampled from the policy. Note that both the policy and the estimator rely solely on the available history of partial observations and actions, rather than having direct access to the true UE state.
\color{black}

Solving~\eqref{eq:P1} is challenging for the following reasons. First, the UE position is never observed directly, and the decision in each slot depends on the whole history $\mathcal{I}_{t-1}$, whose length grows with time. In principle, the history can be summarized by the posterior distribution of $\bm{p}_t$ given $\mathcal{I}_t$, i.e., the belief state, which is a sufficient statistic for decision making. However, this distribution is defined over a continuous area and often has multiple peaks in NLoS regions, which makes it difficult to represent. 
Second, updating the belief state requires the transition probability $p(\bm{p}_t\mid\bm{p}_{t-1})$ and the observation distribution $p(\bm{o}_t\mid\bm{p}_t,\bm{k}_t)$, both of which are site-specific and unknown to the controller.
Even with a channel model, the likelihood of a high-dimensional CFR measurement under multipath propagation has no tractable form, and the dimension of the observation varies with the action. Third, the action determines the PRS cost directly, but it affects the tracking error only indirectly through the information it acquires. A measurement in the current slot reduces the uncertainty not only now but also in the following slots, whereas skipping a slot saves resources at the expense of a growing uncertainty that must be compensated later. The value of an action therefore depends on future decisions, and a myopic allocation is generally suboptimal. Moreover, the value of a measurement depends on how well the estimator $f_{\bm{\phi}}$ exploits it, so the optimal allocation depends on the estimator. These challenges motivate the learned world model in Section~\ref{sec:method}, which summarizes the history in a compact latent belief state, learns how this belief state evolves under different actions, and predicts the resulting tracking error, so that the allocation policy can be optimized without access to the true models.

\section{JEPA-Based World Model for PRS Allocation}
\label{sec:method}

To address the above challenges, we propose JEPA-Loc, which is built on a world model based on JEPA. The world model predicts the future in a compact latent space and only decodes the quantities required by~\eqref{eq:P1}, namely the position estimate and the expected tracking error.

\subsection{Overview}

The JEPA is a self-supervised learning framework that models environmental dynamics by predicting representations of future states in the latent space. By operating in the latent space rather than the raw observation space, JEPA aims to capture predictive and task-relevant information while avoiding the need to predict every detail of future observations, thereby providing a foundation for efficient environment understanding, state prediction, and autonomous decision-making. In this context, JEPA provides the learning principle for training the world model, while the world model itself captures the action-conditioned evolution of latent belief states and supports prediction and decision-making.
In our problem, JEPA introduces a latent state $\bm{z}_t$ to encode information relevant to UE tracking, while the predicted latent state $\bm{z}_{t+j|t}$ represents the anticipated future state conditioned on a sequence of PRS allocation decisions. Building on this idea, we develop a JEPA-based world model for UE tracking, termed JEPA-Loc, which is formulated as follows:
\begin{subequations}\label{eq:overview}
\begin{align}
  \bm{z}_{t|t-1} &= f_{\bm{\phi}_\mathrm{P}}\big(\bm{z}_{t-1},\bm{k}_t\big),
  \label{eq:ov_pred}\\
  \bm{z}_t &= f_{\bm{\phi}_\mathrm{U}}\big(\bm{z}_{t|t-1},\bm{o}_t,\bm{k}_t\big),
  \label{eq:ov_update}\\
  \hat{\bm{p}}_t &= f_{\bm{\phi}_\mathrm{E}}\big(\bm{z}_t\big),
  \label{eq:ov_est}\\
  \hat{e}_{t+j|t} &= g_{\bm{\xi}}\big(\bm{z}_{t+j|t}\big),
  \label{eq:ov_err}\\
  \bm{k}_t &\sim \pi_{\bm{\theta}}\big(\cdot\mid\bm{z}_{t-1}\big).
  \label{eq:ov_policy}
\end{align}
\end{subequations}
\color{black}
Equations~\eqref{eq:ov_pred} and~\eqref{eq:ov_update} constitute the JEPA world model, which
maintains a latent belief state $\bm{z}_t\in\mathbb{R}^{D}$ in a predict-then-update manner.
Together with the position decoder~\eqref{eq:ov_est}, they recursively map the history $\mathcal{I}_t$ to the position estimate, and thus constitute the estimator
$f_{\bm{\phi}}(\mathcal{I}_t)$ in~\eqref{eq:P1} with
$\bm{\phi}=(\bm{\phi}_\mathrm{P},\bm{\phi}_\mathrm{U},\bm{\phi}_\mathrm{E})$. The policy \eqref{eq:ov_policy} acts on the same latent belief state. The error predictor~\eqref{eq:ov_err} estimates the UE tracking error $\hat{e}_{t+j|t}$ in the physical position space from the latent state $\bm{z}_{t+j|t}$ rolled out by~\eqref{eq:ov_pred} without future measurements, so that the cost in~\eqref{eq:P1} can be evaluated for any candidate action sequence without access to the true UE position.

As illustrated in Fig.~\ref{fig:framework}, during online operation, the policy $\pi_{\bm{\theta}}$ determines the PRS allocation $\bm{k}_t$ based on the previous latent belief state $\bm{z}_{t-1}$. The latent predictor $f_{\bm{\phi}_\mathrm{P}}$ predicts $\bm{z}_{t|t-1}$ conditioned on $\bm{k}_t$, while the BSs transmit PRSs according to the allocation decision. Given the resulting channel measurements $\bm{o}_t$, the belief update module $f_{\bm{\phi}_\mathrm{U}}$ refines the predicted latent state to obtain $\bm{z}_t$. The position decoder $f_{\bm{\phi}_\mathrm{E}}$ maps $\bm{z}_t$ to the UE position estimate $\hat{\bm{p}}_t$, while $\bm{z}_t$ is fed back to 
the policy for PRS allocation in the next slot, thereby forming a closed loop. The error predictor $g_{\bm{\xi}}$ serves as an auxiliary module for policy training and is not involved in online inference.

To obtain the desired estimator and resource allocation policy, we decompose \eqref{eq:P1} into an estimation subproblem over $\bm{\phi}$ and a policy optimization subproblem over $\bm{\theta}$, exploiting the fact that the position estimate does not affect future positions or observations. In the following, we first describe how the estimator and error predictor, parameterized by $(\bm{\phi},\bm{\xi})$, are trained on offline trajectories (Section~\ref{sec:wm}), and then explain how the policy $\pi_{\bm{\theta}}$ is optimized through latent imagination using the frozen world model (Section~\ref{sec:action}).
\color{black}

\subsection{JEPA World Model}
\label{sec:wm}

We first consider the estimation subproblem, in which the action sequence $\{\bm{k}_t\}$ is given. We describe the JEPA world model with parameters $\bm{\phi}_\mathrm{P}$ and $\bm{\phi}_\mathrm{U}$, as well as the position decoder and the error predictor built on top of it. In JEPA, the online network encodes the available observations into a latent state, from which the predictor predicts future latent states. In parallel, a target network encodes the actual future observations to generate the corresponding target latent states. During training, the online network is optimized by minimizing the discrepancy between the predicted and target latent states, while the target network is updated through an exponential moving average (EMA) of the corresponding online 
network parameters. Rather than reconstructing raw observations, task-specific decoders can be introduced to extract the information required by downstream tasks.

Following this principle, JEPA-Loc maintains a latent belief state through a recurrent predict-then-update architecture. Starting from the current belief state, the online latent predictor recursively predicts future belief states conditioned on a given action sequence without access to future measurements. 
Meanwhile, the target network, consisting of EMA copies of the latent predictor and belief update module, generates the target belief states by incorporating actual measurements at each slot. The online network is trained to align the predicted belief states with the corresponding target belief states. A position decoder and an error predictor are further introduced to support UE tracking and policy optimization, respectively. In the following, we describe the architecture of each module, followed by the joint training objectives and training setup.

\subsubsection{Latent Prediction}
In the prediction step, the latent predictor takes the previous belief state and the selected action as input and outputs the predicted belief state
\begin{align}
  \bm{z}_{t|t-1}=&f_{\bm{\phi}_\mathrm{P}}\big(\bm{z}_{t-1},\bm{k}_t\big)
  \nonumber \\
  =&\tanh\Big(\bm{z}_{t-1} +\mathrm{MLP}\big(\big[\bm{z}_{t-1}^{\mathsf{T}},
  \bm{e}^{\mathrm{P}}(k_{1,t})^{\mathsf{T}},\dots,\bm{e}^{\mathrm{P}}(k_{N^{\mathrm{BS}},t})^{\mathsf{T}}
  \big]^{\mathsf{T}}\big)\Big),
  \label{eq:predict}
\end{align}
where $\bm{e}^{\mathrm{P}}(\cdot)$ is a learnable action embedding, and $\tanh(\cdot)$ is the activation function that bounds the predicted belief state within the same range as $\bm{z}_t$ across multi-step rollouts. The parameters of the multilayer perceptron (MLP) and $\bm{e}^{\mathrm{P}}(\cdot)$ constitute $\bm{\phi}_\mathrm{P}$. Unlike the prediction step of a Bayesian filter, the latent predictor also takes the action as input. Since
$\bm{z}_{t|t-1}$ is trained to match the belief state after the measurement, it accounts for both the UE movement and the information that the action $\bm{k}_t$ is expected to provide, without access to $\bm{o}_t$. Moreover, the initial belief state is defined as $\bm{z}_0=\bm{w}_0$, where $\bm{w}_0$ is a learnable vector included in $\bm{\phi}_\mathrm{P}$, implicitly capturing the prior information about the initial UE state from the training data.

Note that in the imagination stage, no measurement is available for future slots, and applying the
latent predictor repeatedly without the update step yields a multi-step rollout in the latent space.
Starting from $\bm{z}_{t|t}=\bm{z}_t$, we have
\begin{equation}
  \bm{z}_{t+j|t}=f_{\bm{\phi}_\mathrm{P}}\big(\bm{z}_{t+j-1|t},\,\bm{k}_{t+j}\big),
  \quad j=1,2,\dots,
  \label{eq:rollout}
\end{equation}
where $\bm{z}_{t+j|t}$ denotes the predicted belief state in slot $t+j$ given the information up to slot $t$ and the action sequence $\bm{k}_{t+1:t+j}$. In~\eqref{eq:rollout}, the predicted belief state is fed back into the latent predictor in place of the actual one, which requires the belief state $\bm{z}_t$ obtained in the tracking stage and the predicted belief state $\bm{z}_{t+j|t}$ obtained in the imagination stage to lie in the same latent space. This is achieved by training $\bm{z}_{t|t-1}$ to match the belief state after the measurement. Such rollouts allow the consequences of candidate action sequences to be evaluated before any PRS is transmitted.

\subsubsection{Belief Update}
In the update step, the update operator $f_{\bm{\phi}_\mathrm{U}}$ merges the observation $\bm{o}_t$ into the predicted belief state. It consists of a measurement encoder, a fusion module, and a recurrent update.

For each BS $b$, the measurement in slot $t$ is mapped to a token via the measurement encoder, i.e., 
\begin{equation}
  \bm{u}_{b,t}={\bm{e}^{\mathrm{meas}}_{b,t}}
  +\bm{e}^{\mathrm{BS}}(\bm{q}_b)+\bm{e}^{\mathrm{sc}}(k_{b,t}),
  \label{eq:meas_enc}
\end{equation}
where $\bm{e}^{\mathrm{meas}}_{b,t}$ is the measurement embedding, and the BS-position embedding $\bm{e}^{\mathrm{BS}}(\cdot)$ and the PRS-size embedding $\bm{e}^{\mathrm{sc}}(\cdot)$ map the BS position and the PRS size to features, respectively. All three embeddings have the same dimension $D_u=16$.

The measurement embedding is given by
\begin{equation}
  \bm{e}^{\mathrm{meas}}_{b,t}=
  \begin{cases}
    E\big(\bar{\bm{H}}_{b,t}\big), & m_{b,t}=1,\\
    \bm{u}^{\varnothing}_{b}, & m_{b,t}=0,
  \end{cases}
\end{equation}
where $E$ is the measurement encoder, $\bar{\bm{H}}_{b,t}$ is the preprocessed measurement described below, and $\bm{u}^{\varnothing}_{b}\in\mathbb{R}^{D_u}$ is a
learnable embedding indicating that BS $b$ provides no measurement. Since the number of subcarriers $k_{b,t}$ varies with the action, each CFR measurement is first mapped to a fixed-size tensor through an observation window in the angle--delay domain. Specifically, $\bm{H}_b(\bm{p}_t,k_{b,t})$ is normalized to unit average power and transformed by a two-dimensional inverse discrete Fourier transform along the antenna and subcarrier axes. Along the delay axis, the first $56$ positive-delay taps and the last $8$ negative-delay taps are kept, with zeros inserted between them
when $k_{b,t}<64$. Stacking the real part, the imaginary part, and the magnitude yields $\bar{\bm{H}}_{b,t}\in\mathbb{R}^{3\times N_\mathrm{t}\times 64}$. The encoder $E$ is a convolutional neural network with a ResNet architecture~\cite{he2016deep}: a $3\times3$ convolutional stem is followed by three residual stages with $64$, $128$, and $256$ channels, an average pooling layer, and a fully connected layer that outputs a $D_u$-dimensional feature. The embeddings $\bm{e}^{\mathrm{BS}}(\bm{q}_b)$ and $\bm{e}^{\mathrm{sc}}(k_{b,t})$ are two-layer MLPs with $32$ hidden neurons, which map the BS position and the PRS size to $D_u$-dimensional features, respectively. 

The tokens of all BSs are fused by a Transformer encoder layer $A$
together with a query token derived from the predicted belief state, i.e.,
\begin{equation}
  \bm{u}_t=\Big[A\big(\bm{W}_\mathrm{q}\bm{z}_{t|t-1},\,
  \bm{u}_{1,t},\,\dots,\,\bm{u}_{N^{\mathrm{BS}},t}\big)\Big]_0,
  \label{eq:fusion}
\end{equation}
where $\bm{W}_\mathrm{q}$ is a learnable projection and $[\cdot]_0$ takes the output at the first position, which corresponds to the query token. Through self-attention, the fusion weighs each BS measurement according to the current belief.

Finally, a gated recurrent unit (GRU) cell $B$, whose hidden state is the predicted belief state, merges the fused measurement embedding as
\begin{equation}
  \bm{z}_t=B\big(\bm{z}_{t|t-1},\bm{u}_t\big).
  \label{eq:update}
\end{equation}
Since the GRU output is a convex combination of its hidden state and a $\tanh$-activated candidate,
$\bm{z}_t$ lies in the same range as $\bm{z}_{t|t-1}$. When no PRS is transmitted, the update
only receives the no-measurement tokens, and the belief state is mainly propagated by the latent
predictor. Together, \eqref{eq:meas_enc}--\eqref{eq:update} define the update operator
in~\eqref{eq:ov_update}, i.e.,
$f_{\bm{\phi}_\mathrm{U}}(\bm{z}_{t|t-1},\bm{o}_t,\bm{k}_t)=B(\bm{z}_{t|t-1},\bm{u}_t)$,
where $\bm{\phi}_\mathrm{U}$ collects the parameters of $E$, $A$, $B$, $\bm{W}_\mathrm{q}$, and the
embeddings in~\eqref{eq:meas_enc}. Since $\bm{z}_t$ is a function of $\mathcal{I}_t$, it serves as
a latent belief state that summarizes the information about the UE position acquired up to
slot $t$.

\subsubsection{Position Decoder}
\label{sec:decoder}
With the belief state maintained by the world model, UE tracking reduces to decoding the position
from $\bm{z}_t$. The position decoder $f_{\bm{\phi}_\mathrm{E}}$ outputs the position estimate
\begin{equation}
  \hat{\bm{p}}_t=f_{\bm{\phi}_\mathrm{E}}(\bm{z}_t),
  \label{eq:decoder}
\end{equation}
where $f_{\bm{\phi}_\mathrm{E}}$ is implemented as a two-layer MLP with 256 hidden neurons.

\subsubsection{Error Predictor}
\label{sec:errpred}
To optimize the actions, the controller needs to know how accurately the UE can be tracked under a
candidate action sequence before the corresponding measurements are received. To this end, the
error predictor $g_{\bm{\xi}}$ maps a predicted belief state to an estimate of the tracking error,
i.e.,
\begin{equation}
  \hat{e}_{t+j|t}=g_{\bm{\xi}}\big(\bm{z}_{t+j|t}\big),
  \label{eq:errpred}
\end{equation}
where $\bm{z}_{t+j|t}$ is obtained by the rollout~\eqref{eq:rollout}, and $g_{\bm{\xi}}$ is
implemented as a three-layer MLP with 256 hidden neurons per layer, and a
softplus output that ensures $\hat{e}_{t+j|t}\geq 0$. The combination of the latent predictor and
the error predictor thus provides a learned performance model of the tracker, which maps any
candidate action sequence to its expected tracking error without access to the true position. The error predictor is used only for policy optimization and is not executed during operation.

\subsubsection{Training Objectives}
\label{sec:losses}
Given the action sequences, which are randomly sampled as 
described in Sec. \ref{sec:wm_train}, the JEPA world model, the position decoder, and the error predictor are trained jointly in a single stage. For a mini-batch of $B_\mathrm{bat}$ trajectories of $T$ slots, indexed by $i$, the training loss is
\begin{equation}
  \mathcal{L}_{\mathrm{WM}}=\frac{1}{B_\mathrm{bat}T}\sum_{{i}=1}^{B_\mathrm{bat}}\sum_{t=1}^{T}
  \Big(\mathcal{L}^{({i})}_{\mathrm{pred},t}
  +\lambda_{\mathrm{pos}}\mathcal{L}^{({i})}_{\mathrm{pos},t}
  +\lambda_{\mathrm{err}}\mathcal{L}^{({i})}_{\mathrm{err},t}
  +\lambda_{\mathrm{bs}}\mathcal{L}^{({i})}_{\mathrm{bs},t}\Big),
  \label{eq:L_WM}
\end{equation}
which is minimized with respect to $\bm{\phi}$, $\bm{\xi}$, and the parameters $\bm{\zeta}$ of an
auxiliary per-BS position head, where $\lambda_{\mathrm{pos}}$, $\lambda_{\mathrm{err}}$, and
$\lambda_{\mathrm{bs}}$ are weighting coefficients. The prediction loss
$\mathcal{L}_{\mathrm{pred},t}$ learns the latent dynamics in a self-supervised manner, the position
loss $\mathcal{L}_{\mathrm{pos},t}$ anchors the belief state to the UE position, the error
prediction loss $\mathcal{L}_{\mathrm{err},t}$ trains the error predictor, and the per-BS position
loss $\mathcal{L}_{\mathrm{bs},t}$ guides the measurement encoder. For brevity, the trajectory index $i$ is omitted in the following.

\paragraph{Prediction Loss}
Following the JEPA principle~\cite{assran2025vjepa}, the latent predictor is trained to predict future belief states rather than to reconstruct future observations. Given the predicted belief states $\bm{z}_{t+j|t}$ rolled out by~\eqref{eq:rollout} under the recorded actions, the prediction loss over a horizon of $T_\mathrm{p}$ slots is defined as
\begin{equation}
  \mathcal{L}_{\mathrm{pred},t}=\sum_{j=1}^{T_\mathrm{p}}
  \frac{1}{D}\big\|\bm{z}_{t+j|t}-
  \mathrm{sg}\big(\bar{\bm{z}}_{t+j}\big)\big\|_2^2,
  \label{eq:L_pred}
\end{equation}
where $\mathrm{sg}(\cdot)$ denotes the stop-gradient operator, and $\bar{\bm{z}}_{t+j}$ is the target belief state obtained by running the target network on the actual history $\mathcal{I}_{t+j}$ with the same noise realization. The target network has the same architecture as the online 
pipeline~\eqref{eq:predict}--\eqref{eq:update}, with parameters $\bar{\bm{\phi}}_\mathrm{P}$ and $\bar{\bm{\phi}}_\mathrm{U}$  initialized from the corresponding online parameters, i.e.,  $(\bar{\bm{\phi}}_\mathrm{P},\bar{\bm{\phi}}_\mathrm{U}) =(\bm{\phi}_\mathrm{P},\bm{\phi}_\mathrm{U})$. To provide stable prediction targets, the target network is not updated by gradient descent but through an EMA of the online network parameters~\cite{assran2025vjepa}:
\begin{equation}
(\bar{\bm{\phi}}_\mathrm{P},\bar{\bm{\phi}}_\mathrm{U})
  \leftarrow
  \mu(\bar{\bm{\phi}}_\mathrm{P},\bar{\bm{\phi}}_\mathrm{U})
  +(1-\mu)(\bm{\phi}_\mathrm{P},\bm{\phi}_\mathrm{U}),
  \label{eq:ema}
\end{equation}
where $\mu=0.996$ is the EMA coefficient, and the update is performed after each gradient step on the online network parameters.

\color{black}

Since the future measurements are random given the current information, the predictor minimizing~\eqref{eq:L_pred} approximates the conditional mean of the future target belief state. As a result, $\bm{z}_{t+j|t}$ does not encode the content of a specific future measurement, but it encodes how much information the candidate actions are expected to provide. Moreover, by minimizing~\eqref{eq:L_pred}, $\bm{z}_{t+j|t}$ is driven towards the belief
state after the measurement, so that the predicted and the actual belief states are encouraged to lie in a common latent space. This makes it reasonable to feed the predicted belief states into the latent predictor in~\eqref{eq:rollout} for future prediction.

\paragraph{Position Loss}
The position loss anchors the belief state to the UE position by minimizing the tracking error of the position decoder~\eqref{eq:decoder},
\begin{equation}
  \mathcal{L}_{\mathrm{pos},t}=\big\|f_{\bm{\phi}_\mathrm{E}}(\bm{z}_t)-\bm{p}_t\big\|_2.
  \label{eq:L_pos}
\end{equation}
Its gradient is propagated through the update operator and the latent predictor, which forces the update operator to exploit the measurements and the belief state to retain position-relevant information.

\paragraph{Error Prediction Loss}
Let $e_{t+j}=\|f_{\bm{\phi}_\mathrm{E}}(\bm{z}_{t+j})-\bm{p}_{t+j}\|_2$ be the tracking error actually achieved with the measurements. The objective in~\eqref{eq:P1} penalizes the expected tracking error. Therefore, the error predictor~\eqref{eq:errpred} should estimate the conditional mean $\mathbb{E}[e_{t+j}\mid\mathcal{I}_t,\bm{k}_{t+1:t+j}]$. A squared loss on $e_{t+j}$ has this minimizer. However, the tracking error spans several orders of magnitude, from centimeters when the UE is tracked to tens of meters when it is lost. As a result, the squared loss is dominated by the few largest errors. Through the shared latent space, it also overwhelms the position loss. We therefore adopt the negative log-likelihood of an exponential distribution with mean $g_{\bm{\xi}}(\bm{z}_{t+j|t})$ as the loss, i.e.,
\begin{equation}
  \mathcal{L}_{\mathrm{err},t}=\sum_{j=1}^{T_\mathrm{p}}
  \Big(\log g_{\bm{\xi}}(\bm{z}_{t+j|t})
  +\frac{\mathrm{sg}(e_{t+j})}{g_{\bm{\xi}}(\bm{z}_{t+j|t})}\Big).
  \label{eq:L_err}
\end{equation}
Setting the derivative of its conditional expectation with respect to $g_{\bm{\xi}}(\bm{z}_{t+j|t})$ to zero shows that the minimizer is $\mathbb{E}[e_{t+j}\mid\mathcal{I}_t,\bm{k}_{t+1:t+j}]$ for any distribution of the tracking error, so that the predicted errors are consistent with the objective in~\eqref{eq:P1}. Moreover, the derivative of each term in~\eqref{eq:L_err} with respect to $\log g_{\bm{\xi}}(\bm{z}_{t+j|t})$ equals the relative residual $1-e_{t+j}/g_{\bm{\xi}}(\bm{z}_{t+j|t})$, which keeps the loss well scaled across error magnitudes. The stop-gradient operator ensures that the tracking error serves only as a target, so that the estimator is not altered to match the prediction.

\paragraph{Per-BS Position Loss}
The position loss~\eqref{eq:L_pos} supervises the measurement encoder only indirectly, through the fusion module and the recurrent update. To guide the encoder directly, an auxiliary position head $h_{\bm{\zeta}}$, implemented by an MLP, estimates the UE position from the token of each BS that provides a valid measurement, i.e.,
\begin{equation}
  \mathcal{L}_{\mathrm{bs},t}=\frac{1}{|\mathcal{B}_t|}\sum_{b\in\mathcal{B}_t}
  \big\|h_{\bm{\zeta}}(\bm{u}_{b,t})-\bm{p}_t\big\|_2,
  \label{eq:L_bs}
\end{equation}
where $\mathcal{B}_t=\{b\in\mathcal{B}\mid m_{b,t}=1\}$ and the loss is omitted for slots with
$\mathcal{B}_t=\varnothing$. This loss encourages each token to encode the geometric features of its own measurement, independently of the other BSs and of the history. In this way, the learning of the measurement encoder is guided directly, which reduces the number of training epochs required for convergence.

\subsubsection{Training of the World Model}
\label{sec:wm_train}

The training procedure of the world model is summarized in Algorithm~\ref{alg:wm}. In each
iteration, a mini-batch of training trajectories is drawn, and the actions are generated by a given behavior policy, from which the observations are obtained by cropping the full-band CFRs. The online and target networks then filter the same observations to produce the belief states and the target belief states, respectively. From each belief state, the latent predictor is rolled out for $T_\mathrm{p}$ slots under the recorded actions, and the losses~\eqref{eq:L_pred}, \eqref{eq:L_pos}, \eqref{eq:L_err}, and~\eqref{eq:L_bs} are evaluated. The online parameters are updated by a gradient step on~\eqref{eq:L_WM}, after which the target parameters are updated by~\eqref{eq:ema}. 

\begin{algorithm}[t]
\caption{Training of the JEPA world model}
\label{alg:wm}
\begin{algorithmic}[1]
\REQUIRE Training trajectories $\{\bm{H}_b(\bm{p}_t,\cdot),\bm{p}_t\}_{t=1}^{T}$ with full-band
  CFRs; mini-batch size $B_\mathrm{bat}$; prediction horizon $T_\mathrm{p}$; loss weights
  $\lambda_{\mathrm{pos}},\lambda_{\mathrm{err}},\lambda_{\mathrm{bs}}$; EMA weight $\mu$
\ENSURE World-model and tracker parameters $\bm{\phi}=(\bm{\phi}_\mathrm{P},\bm{\phi}_\mathrm{U},
  \bm{\phi}_\mathrm{E})$ and $\bm{\xi}$
\STATE Initialize $\bm{\phi}$, $\bm{\xi}$, and the auxiliary head $h_{\bm{\zeta}}$ randomly, and
  set $(\bar{\bm{\phi}}_\mathrm{P},\bar{\bm{\phi}}_\mathrm{U})\leftarrow
  (\bm{\phi}_\mathrm{P},\bm{\phi}_\mathrm{U})$
\FOR{epoch $=1,\dots,N_\mathrm{ep}$}
  \FOR{each mini-batch of $B_\mathrm{bat}$ random training trajectories of $T$ slots}
    \STATE Draw the actions $\bm{k}_{1:T}$ of each trajectory from a given behavior policy, and
      compute $m_{b,t}$
    \STATE Generate the observations $\bm{o}_{1:T}$ by cropping the CFRs to $\bm{k}_{1:T}$
    \STATE Set the initial belief states $\bm{z}_0$ and $\bar{\bm{z}}_0$
    \STATE \textit{Online filtering:} compute $\bm{z}_{t|t-1}$ and $\bm{z}_t$,
      $t=1,\dots,T$, by~\eqref{eq:predict}--\eqref{eq:update}
    \STATE \textit{Target filtering:} compute $\bar{\bm{z}}_t$, $t=1,\dots,T$,
      by~\eqref{eq:predict}--\eqref{eq:update} with the EMA parameters
      $(\bar{\bm{\phi}}_\mathrm{P},\bar{\bm{\phi}}_\mathrm{U})$ on the same observations, without
      gradient
    \STATE \textit{Rollout:} for each $t$, compute $\bm{z}_{t+j|t}$,
      $j=1,\dots,T_\mathrm{p}$, by~\eqref{eq:rollout} under the recorded actions
    \STATE Compute the tracking errors $e_t=\|f_{\bm{\phi}_\mathrm{E}}(\bm{z}_t)-\bm{p}_t\|_2$ and
      the losses~\eqref{eq:L_pred}, \eqref{eq:L_pos}, \eqref{eq:L_err}, and~\eqref{eq:L_bs}
    \STATE Update $\bm{\phi}$, $\bm{\xi}$, and $\bm{\zeta}$ by one gradient step on
      $\mathcal{L}_{\mathrm{WM}}$ in~\eqref{eq:L_WM}
    \STATE Update $(\bar{\bm{\phi}}_\mathrm{P},\bar{\bm{\phi}}_\mathrm{U})$ by~\eqref{eq:ema}
  \ENDFOR
\ENDFOR
\end{algorithmic}
\end{algorithm}

Since the actions in the training data are determined by the behavior policy, the behavior policy should cover diverse measurement patterns, including consecutive slots without measurements. Each training trajectory is therefore generated, with equal probability, by one of three behavior
policies.
1) \emph{Uniform}: each $k_{b,t}$ is drawn uniformly from $\mathcal{K}$.
2) \emph{Random skipping}: each slot is skipped entirely with a per-trajectory probability drawn from $\mathcal{U}[0,0.7]$, and each BS is skipped with a per-BS probability drawn from $\mathcal{U}[0,0.6]$.
The remaining $k_{b,t}$ are drawn uniformly from $\mathcal{K}\setminus\{0\}$.
3) \emph{Persistent subsets}: in each block of $20$ slots, a random nonempty subset of BSs is measured with a fixed PRS size drawn from $\mathcal{K}\setminus\{0\}$, and entire slots are additionally skipped as in policy 2).
Unlike the uniform policy, the latter two expose the world model to long gaps without measurements and to persistent BS subsets, which are typical of the learned allocation policy.


\subsection{Action Optimization in Latent Imagination}
\label{sec:action}
\begin{figure*}[t]
    \centering
    \begin{tikzpicture}
        \node[anchor=south west,inner sep=0pt] (image) at (0,0)
        {\includegraphics[width=0.91\textwidth]{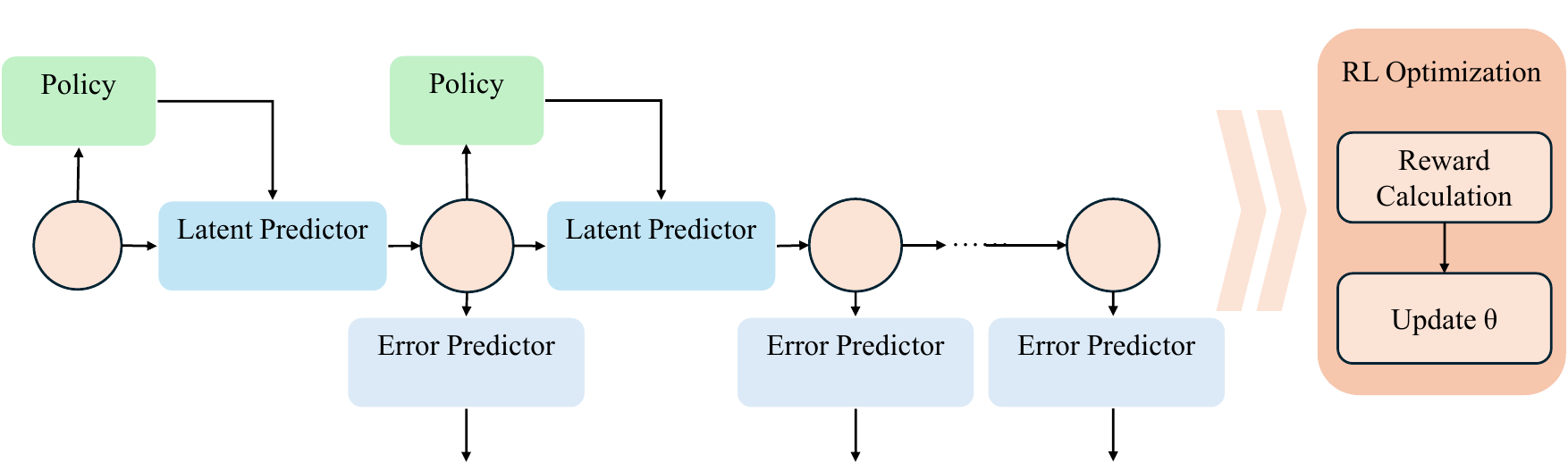}};

        \begin{scope}[x={(image.south east)},y={(image.north west)},
                      font=\small]

            \node at (0.050,0.750) {$\pi_{\bm{\theta}}$};
            \node at (0.298,0.750) {$\pi_{\bm{\theta}}$};

            \node at (0.174,0.425) {$f_{\bm{\phi}_\mathrm{P}}$};
            \node at (0.422,0.425) {$f_{\bm{\phi}_\mathrm{P}}$};

            \node at (0.050,0.470) {$\bm{z}_t$};
            \node at (0.298,0.470) {$\bm{z}_{t+1|t}$};
            \node at (0.546,0.470) {$\bm{z}_{t+2|t}$};
            \node at (0.711,0.470) {$\bm{z}_{t+T_\mathrm{h}|t}$};

            \node[above] at (0.138,0.785) {$\bm{k}_{t+1}$};
            \node[above] at (0.386,0.785) {$\bm{k}_{t+2}$};

            \node at (0.298,0.175) {$g_{\bm{\xi}}$};
            \node at (0.546,0.175) {$g_{\bm{\xi}}$};
            \node at (0.706,0.175) {$g_{\bm{\xi}}$};

            \node[below] at (0.298,0.005) {$\hat{e}_{t+1|t}$};
            \node[below] at (0.546,0.005) {$\hat{e}_{t+2|t}$};
            \node[below] at (0.710,0.005) {$\hat{e}_{t+T_\mathrm{h}|t}$};

        \end{scope}
    \end{tikzpicture}
    \caption{RL-based policy optimization through latent imagination
    using the frozen latent predictor and error predictor.}
    \label{fig:action_optimization}
\end{figure*}

Once trained, the latent predictor and the error predictor form a simulator of the tracker, which evaluates any action sequence without transmitting PRSs or knowing the true position. A natural way to exploit this simulator is MPC, which searches in each slot for the action sequence that minimizes the predicted cost over a finite horizon and executes its first
action. However, the number of candidate sequences grows as $M^{N^{\mathrm{BS}}T_\mathrm{h}}$ with the horizon $T_\mathrm{h}$, so that exhaustive search is only feasible for very short horizons. The effect of the actions beyond the horizon is ignored, which tends to favor skipping measurements whose benefit
appears only later, and the search has to be repeated online in every slot. To address these issues, we exploit the simulator through RL. A value network accounts for the long-term effect of each action beyond the imagination horizon, and the optimization is amortized into a policy that requires only a single forward pass per slot during operation. Fig.~\ref{fig:action_optimization} illustrates how the policy is optimized via RL using imagined latent trajectories and the corresponding predicted tracking errors. Starting from the belief state $\bm{z}_t$ obtained through tracking at slot $t$, the latent predictor recursively generates future belief states $\bm{z}_{t+j|t}$ conditioned on a sequence of actions. For each imagined slot, the error predictor estimates the corresponding UE tracking error $\hat{e}_{t+j|t}$. This process can be used for reward calculation and model-based reinforcement learning to learn a PRS allocation policy that minimizes the long-term cost.

\subsubsection{Policy Training in Latent Imagination}
To avoid an output layer over all $M^{N^{\mathrm{BS}}}$ joint actions, the policy
in~\eqref{eq:ov_policy} is factorized over the BSs as
\begin{equation}
  \pi_{\bm{\theta}}(\bm{k}\mid\bm{z})=\prod_{b\in\mathcal{B}}\pi_{\bm{\theta},b}(k_b\mid\bm{z}),
  \label{eq:policy}
\end{equation}
where each factor $\pi_{\bm{\theta},b}$ is a categorical distribution over $\mathcal{K}$. The policy is an MLP with two hidden layers of $256$ neurons, which outputs $M$ logits for each BS. In this way, the output size grows only linearly with $N^{\mathrm{BS}}$, and the BSs
are still coordinated through the shared input $\bm{z}$.

The policy is trained on imagined trajectories. Starting from a belief state obtained by tracking, i.e., $\bm{z}_{t|t}=\bm{z}_t$, the policy and the latent predictor are applied alternately for $j=1,\dots,T_\mathrm{h}$ as
\begin{align}
  \bm{k}_{t+j} & \sim\pi_{\bm{\theta}}\big(\cdot\mid\bm{z}_{t+j-1|t}\big),\quad \nonumber \\
  \bm{z}_{t+j|t}  &=f_{\bm{\phi}_\mathrm{P}}\big(\bm{z}_{t+j-1|t},\bm{k}_{t+j}\big).
\end{align}
The reward of each imagined slot is the negative of
the predicted per-slot cost, i.e.,
\begin{equation}
  r_{t+j}=-c(\bm{k}_{t+j})-\omega\,g_{\bm{\xi}}\big(\bm{z}_{t+j|t}\big),
  \label{eq:imag_reward}
\end{equation}
where the PRS cost $c(\cdot)$ is known, and the tracking error in~\eqref{eq:stage_cost} is replaced by
the output of the error predictor~\eqref{eq:errpred}. Since the latent predictor is deterministic,
the randomness of the future measurements is already averaged out in $g_{\bm{\xi}}$, and the
imagined trajectory is random only through the start state and the sampled actions.

The policy is trained to maximize the discounted imagined return
\begin{equation}
  \hat{J}(\bm{\theta})=\mathbb{E}\Big[\sum_{j=1}^{T_\mathrm{h}}\gamma^{j-1}r_{t+j}
  +\gamma^{T_\mathrm{h}}V_{\bm{\nu}}\big(\bm{z}_{t+T_\mathrm{h}|t}\big)\Big],
  \label{eq:imag_obj}
\end{equation}
where $\gamma\in(0,1)$ is the discount factor. Note that the discounted objective is generally not equivalent to the original average-cost objective in~\eqref{eq:P1}. Here, we use the discounted objective as an approximation and choose $\gamma$ close to one to emphasize long-term performance. The value network $V_{\bm{\nu}}(\bm{z})$ estimates the discounted future reward from the belief state $\bm{z}$, and it has the same structure as the policy with a scalar output. The term $\gamma^{T_\mathrm{h}}V_{\bm{\nu}}(\cdot)$ accounts for the reward beyond the imagination horizon, so that the policy considers the long-term effect of its actions even with a short $T_\mathrm{h}$. Moreover, since the predicted and the tracked belief states lie in the same latent space, the policy trained on $\bm{z}_{t+j-1|t}$ can be applied directly to $\bm{z}_{t-1}$ during operation.

\subsubsection{Policy Optimization}
The policy is optimized by proximal policy optimization 
(PPO)~\cite{schulman2017proximal}. We adopt PPO due to its simplicity and stable policy updates. However, as an on-policy algorithm, 
PPO requires frequent sampling of new trajectories. In our framework, these trajectories can be efficiently generated through latent imagination without interacting with the physical environment. In each iteration, $N_\mathrm{s}$ start states are drawn, and rollouts are generated by the current policy, denoted by $\pi_{\bm{\theta}_\mathrm{old}}$. The advantage of each imagined action is estimated by generalized advantage estimation (GAE)~\cite{schulman2017proximal} as
\begin{equation}
  \hat{A}_j=\sum_{l=0}^{T_\mathrm{h}-j}(\gamma\lambda_\mathrm{GAE})^{l}\,\delta_{j+l},
  \label{eq:gae}
\end{equation}
where $\delta_j=r_{t+j}+\gamma V_{\bm{\nu}}(\bm{z}_{t+j|t})
-V_{\bm{\nu}}(\bm{z}_{t+j-1|t})$ is the temporal-difference error of the $j$-th imagined slot,
and $\lambda_\mathrm{GAE}\in[0,1]$ balances the bias and the variance of the estimate. The policy and value networks are then updated for several epochs over
mini-batches of the imagined slots by minimizing
\begin{align}
  \mathcal{L}_{\mathrm{PPO}}=&-\mathbb{E}\Big[\min\big(\rho_j\hat{A}_j,\,
  \mathrm{clip}(\rho_j,1-\epsilon,1+\epsilon)\hat{A}_j\big)\Big] \nonumber \\
  &+c_\mathrm{v}\,\mathbb{E}\Big[\big(V_{\bm{\nu}}(\bm{z}_{t+j-1|t})-R_j\big)^2\Big],
  \label{eq:L_ppo}
\end{align}
where
$\rho_j=\pi_{\bm{\theta}}(\bm{k}_{t+j}\mid\bm{z}_{t+j-1|t})/
\pi_{\bm{\theta}_\mathrm{old}}(\bm{k}_{t+j}\mid\bm{z}_{t+j-1|t})$ is the probability ratio,
which by~\eqref{eq:policy} is the product of the per-BS ratios, $\epsilon$ is the clipping parameter, $R_j=\hat{A}_j+V_{\bm{\nu}}(\bm{z}_{t+j-1|t})$ is the value target computed with the parameters before the update, and $c_\mathrm{v}$ is a weighting coefficient. The first term increases the probability of actions with positive advantages, and the clipping limits how far a single update can move the policy. The second term trains the value network.

\section{Numerical Results}
\label{sec:results}

\subsection{Simulation Setup}
\label{sec:setup}
\begin{figure}[t]
    \centering
    \includegraphics[scale=0.4]{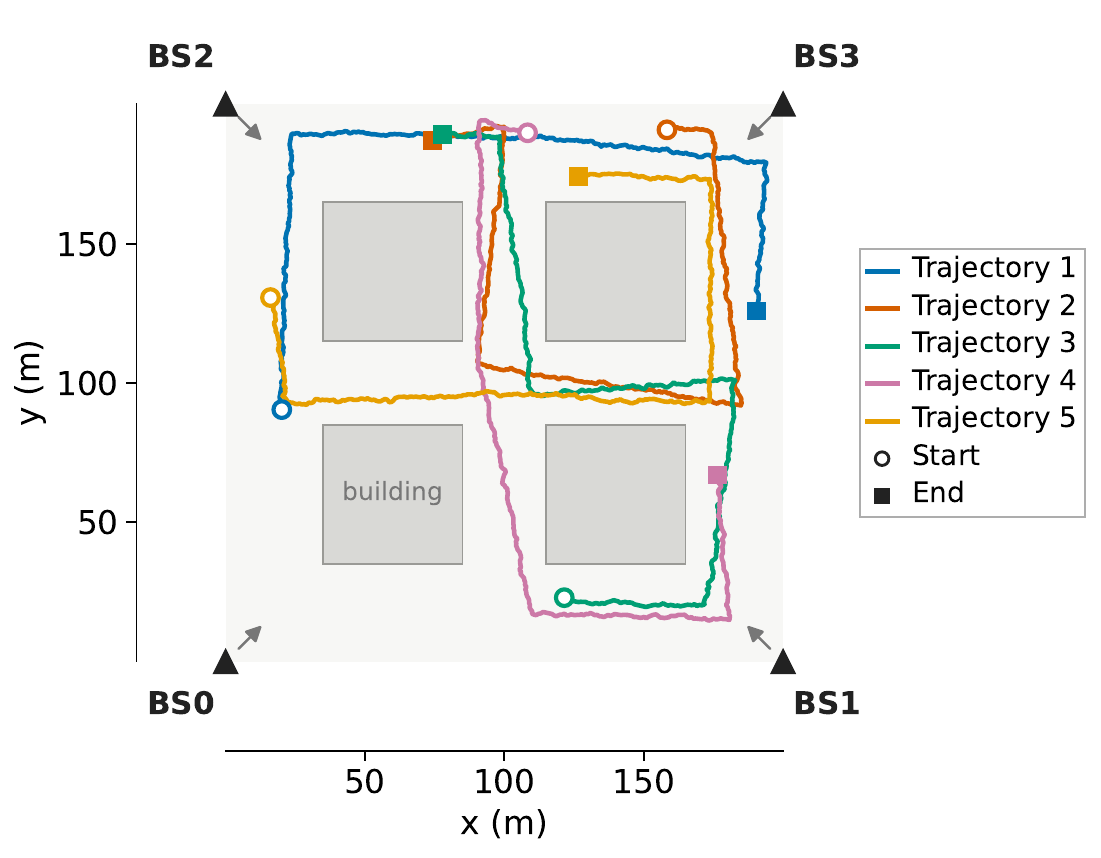}
    \vspace{-3mm}
    \caption{Ray-tracing environment with BS locations and 5 representative UE trajectories}
    \label{fig:environment}
\end{figure}
The environment is a $200\times200$\,m$^2$ urban area with four
$50\times50\times10$\,m$^3$ concrete buildings centered at
$(60,60)$, $(140,60)$, $(60,140)$, and $(140,140)$\,m,
separated by $35$\,m wide outer streets and a $30$\,m wide
central cross street; the ground is modeled as medium dry ground.
Four BSs are placed at the corners at a height of $18$\,m,
with their arrays oriented towards the center of the area. 
Channels are generated by ray tracing with Sionna~\cite{hoydis2022sionna}
at $f_\mathrm{c}=3.5$\,GHz over $100$ subcarriers with
$\Delta f=100$\,kHz, and the PRS occupies the central $k_{b,t}$
of them. The UE height is $1.5$~m, and each BS uses a ULA of $N_\mathrm{t}=8$ antennas.
The PRS size set is $\mathcal{K}=\{0,20,40,60,80,100\}$,
i.e., $0$ to $10$\,MHz per BS, so that
$c(\bm{k}_t)\in[0,400]$. The transmit power is $P_{\mathrm{tx}}=-10$~dBm per subcarrier per antenna port. The receiver noise power is $N_0\Delta f=-117$~dBm per subcarrier. The coverage threshold is $\gamma_{\mathrm{th}}=-10$~dB. Inter-BS interference is not considered.

The initial UE positions are randomly generated within the feasible
walking region. The UE follows a Manhattan-grid route model~\cite{etsi_umts3003}:
at every intersection it goes straight with probability $0.5$
and turns left or right with probability $0.25$ each, without
turning back, and each visited intersection is jittered uniformly
by up to $\pm12$\,m.
In each slot, the UE advances along the route by $v_t\Delta t$
and is shifted perpendicular to the walking direction by a lateral
offset $\ell_t$.
Both follow Gauss--Markov processes, i.e.,
$v_t=\alpha_v v_{t-1}+(1-\alpha_v)v_0+
\sigma_v\sqrt{1-\alpha_v^2}\,w_t$
and
$
\ell_t=\alpha_\ell\ell_{t-1}+
\sigma_\ell\sqrt{1-\alpha_\ell^2}\,w'_t,$
where $w_t,w'_t\sim\mathcal{N}(0,1)$ are independent.
The mean speed $v_0\sim\mathcal{U}[0.8,1.6]$\,m/s is drawn
per trajectory, and $\alpha_v=0.9$, $\sigma_v=0.1$\,m/s,
$\alpha_\ell=0.78$, and $\sigma_\ell=0.5$\,m,
with $\ell_t$ clipped to $\pm1.5$\,m.
The slot duration is set to $\Delta t=0.5$\,s.
The dataset contains $500$ training, $50$ validation, and
$100$ test trajectories of $400$ slots. Fig.~\ref{fig:environment} illustrates the ray-tracing environment, including the BS locations and five representative UE trajectories.

The belief state has dimension $D=256$. The world model is trained with AdamW at a learning rate of $3\times10^{-4}$, a weight decay of $10^{-4}$, and a one-cycle schedule, using mini-batches of $B_\mathrm{bat}=16$ trajectories. The prediction horizon is $T_\mathrm{p}=8$, and the loss weights are $\lambda_\mathrm{pos}=\lambda_\mathrm{err}=\lambda_\mathrm{bs}=1$. For PPO, we use $N_\mathrm{s}=4096$ start states, an imagination horizon $T_\mathrm{h}=8$, $\gamma=0.97$, $\lambda_{\text{GAE}}=0.95$, $\epsilon=0.2$, and $c_\mathrm{v}=0.5$, and train with Adam at a learning rate of $3\times10^{-4}$ for $1500$ iterations.

\subsection{Baselines and Evaluation Metrics}

We consider two tracking baselines: (i) NN+KF, where a neural network independently estimates the UE position from the channel measurements of each BS, and the resulting position estimates are fused using a KF~\cite{pan2026active}, and (ii) MUSIC+EKF, which combines MUSIC-based positioning with an extended KF (EKF)~\cite{koivisto2017joint}. For each tracker, we consider model predictive control (MPC) as a planning baseline~\cite{de2021radar}, with planning horizons of 1 and 4 slots. In particular, 4-step MPC solves the PRS allocation over the next 4 slots using the cross-entropy method (CEM) with $1024$ samples per iteration, and executes only the first decision before replanning. Different tracking and resource allocation methods are combined to evaluate their joint performance. We evaluate the performance using three metrics: (i) the mean tracking error $\frac{1}{T}\sum_{t=1}^{T}\|\bm{p}_t-\hat{\bm{p}}_t\|_2$, (ii) the average PRS resource consumption $\frac{1}{T}\sum_{t=1}^{T}\sum_{b\in\mathcal{B}}k_{b,t}$, and (iii) the average cost defined in (6). In addition, we compare the online computational complexity of different resource allocation methods in terms of their average execution time.

\subsection{Tracking Performance}
\begin{figure*}[t]
    \centering
    \captionsetup[subfigure]{justification=centering, font=footnotesize, skip=5pt}
    \begin{minipage}[t]{0.31\textwidth}
        \centering
        \subfloat[Versus PRS size.\label{fig:track_prs}]{%
            \includegraphics[height=3.8cm]{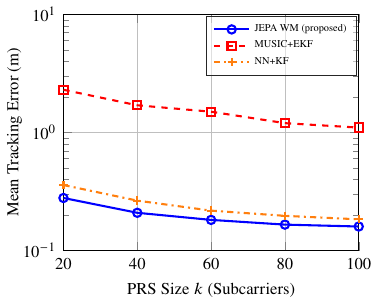}}
    \end{minipage}\hspace{0.02\textwidth}%
    \begin{minipage}[t]{0.31\textwidth}
        \centering
        \subfloat[Versus number of measuring BSs.\label{fig:track_nbs}]{%
            \includegraphics[height=3.8cm]{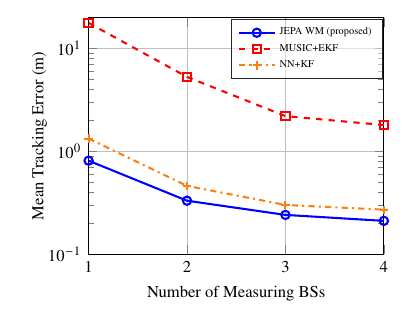}}
    \end{minipage}\hspace{0.02\textwidth}%
    \begin{minipage}[t]{0.31\textwidth}
        \centering
        \subfloat[Versus measurement interval.\label{fig:track_interval}]{%
            \includegraphics[height=3.8cm]{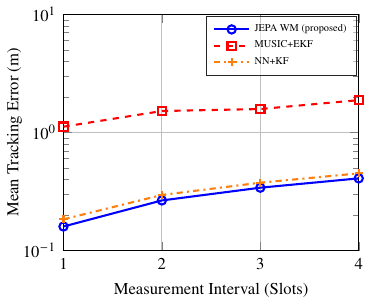}}
    \end{minipage}
    \caption{Mean tracking error of the proposed JEPA world model, MUSIC+EKF, and NN+KF under fixed PRS
    allocations. (a) All 4 BSs measure in every slot with PRS size $k\in\{20,40,60,80,100\}$.
    (b) 1 to 4 BSs measure in every slot with $k=40$. (c) All 4 BSs measure with $k=100$ in every $N_{\mathrm{int}}$-th slot and skip the others.}
    \label{fig:tracking}
\end{figure*}

We first evaluate the tracking performance under fixed PRS allocations, i.e., without the policy. The proposed method tracks the UE by the predict-then-update recursion~\eqref{eq:ov_pred}--\eqref{eq:ov_est}. Fig.~\ref{fig:tracking} shows the mean tracking error on the test trajectories versus the PRS size, the number of measuring BSs, and the measurement interval.
In Fig.~\ref{fig:tracking}(a), all 4 BSs measure in every slot with the same number of subcarriers $k$. The error of all methods decreases with $k$, and the proposed JEPA-Loc achieves the lowest error for all $k$, from $0.28$\,m at $k=20$ to $0.16$\,m at $k=100$. With $k=20$, JEPA-Loc reduces the tracking error by $22\%$ and $88\%$ compared with NN+KF and MUSIC+EKF, respectively. 
In Fig.~\ref{fig:tracking}(b), the number of measuring BSs varies from 1 to 4, and each of them measures in every slot with $k=40$. The error of all methods decreases as more BSs measure, and JEPA-Loc achieves the lowest error in all cases, from $0.81$~m with 1 BS to $0.21$~m with 4 BSs. With a single BS, JEPA-Loc reduces the tracking error by $39\%$ and $95\%$ compared with NN+KF and MUSIC+EKF, respectively. 
In Fig.~\ref{fig:tracking}(c), all 4 BSs measure with $k=100$ in every $N_{\mathrm{int}}$-th slot and skip the other slots, where $N_{\mathrm{int}}$ denotes the measurement interval. The error of all methods increases with $N_{\mathrm{int}}$, since the UE position has to be predicted over the slots without measurements. JEPA-Loc achieves the lowest error for all $N_{\mathrm{int}}$, from $0.16$\,m with $N_{\mathrm{int}}=1$ to $0.41$\,m with $N_{\mathrm{int}}=4$. With $N_{\mathrm{int}}=4$, JEPA-Loc reduces the tracking error by $9\%$ and $78\%$ compared with NN+KF and MUSIC+EKF, respectively.

\begin{figure}[t]
    \centering
    \subfloat[Average overall cost versus the trade-off weight $\omega$.]{%
        \includegraphics[width=0.7\columnwidth]{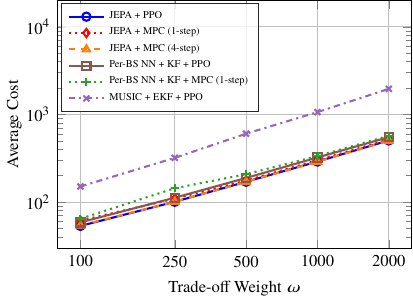}
        \label{fig:cost_omega}
    }

    \vspace{2mm}

    \subfloat[Trade-off between the average PRS cost and the mean tracking error.]{%
        \includegraphics[width=0.7\columnwidth]{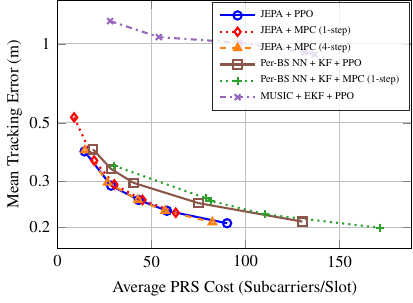}
        \label{fig:pareto}
    }
    \caption{Performance comparison of different PRS allocation
    methods on the test set, where
    $\omega\in\{100,250,500,1000,2000\}$.}
    \label{fig:allocation_results}
\end{figure}

\subsection{Resource Allocation Performance}
We next evaluate the PRS allocation. For each tracker, the policy is trained with different values of the weight $\omega$ in~\eqref{eq:stage_cost}, and each value yields one point of average PRS cost and mean tracking error on 
the test trajectories. Fig.~\ref{fig:allocation_results}(a) shows the average cost in~\eqref{eq:stage_cost} versus $\omega$. For all methods, the cost increases with $\omega$, since a larger $\omega$ puts more weight on the tracking error. Using PPO as the allocation method, JEPA-Loc reduces the cost by $8.4\%$--$10.2\%$ and $64.5\%$--$74.2\%$ compared with NN+KF and MUSIC+EKF, respectively. This is because 
JEPA-Loc achieves a higher tracking accuracy than NN+KF and MUSIC+EKF, which leads to a better overall performance after the PRS allocation is optimized. With JEPA-Loc as the tracker, PPO and 4-step MPC achieve almost the same overall cost. In contrast, 1-step MPC yields a higher cost, e.g., $15\%$ higher than PPO at $\omega=100$. It only looks one slot ahead and ignores that a measurement also reduces the tracking error in later slots. Nevertheless, 4-step MPC has to search over the action sequences of 4 slots online in every slot, which leads to a high computational complexity, whereas PPO only requires a single forward pass of the policy. 

Fig.~\ref{fig:allocation_results}(b) further shows the trade-off between the PRS cost and the tracking error, illustrating where the gain of JEPA-Loc comes from. With the same PPO allocation, JEPA-Loc achieves a tracking error of $0.21$\,m with about $90$ subcarriers per slot, whereas NN+KF needs about $130$ subcarriers per slot for the same error, i.e., JEPA-Loc saves about $31\%$ of the PRS resources. MUSIC+EKF remains above $0.9$\,m even with more than $130$ subcarriers per slot. This is because a more accurate tracker needs fewer and narrower measurements to maintain the same tracking accuracy, so that the 
allocation can skip more transmissions and use smaller PRS sizes.

\begin{figure*}[t]
  \centering
  \includegraphics[width=0.98\textwidth]{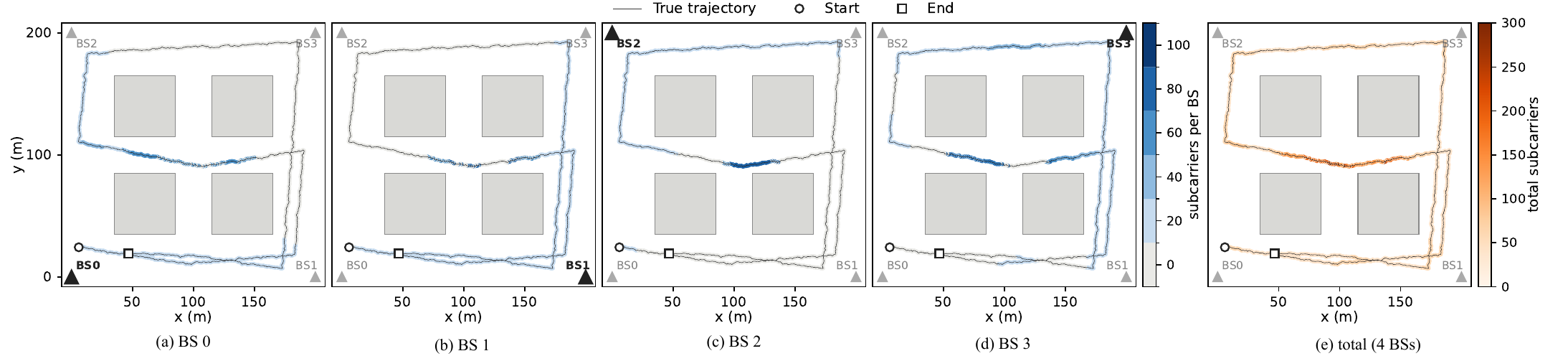}
  \caption{PRS allocation of JEPA-Loc along a long trajectory. (a)--(d) PRS cost of BS~0 to BS~3 along the trajectory. (e) Total PRS cost of all BSs along the trajectory.}
  \label{fig:trajectory}
\end{figure*}

Fig.~\ref{fig:trajectory} illustrates the PRS allocation of JEPA-Loc along a long UE trajectory spanning 1400 slots. From Fig.~\ref{fig:trajectory}(a)--(d), each BS allocates more PRS when it has a LoS path to the UE. When a BS is NLoS while other BSs have LoS paths, it allocates less PRS or no PRS at all. This shows that the policy learns which BSs provide useful measurements at each position. Fig.~\ref{fig:trajectory}(e) shows the total PRS cost along the trajectory. In the central part, where all 4 BSs are in NLoS, the policy uses more PRS than at the positions with LoS BSs. This is because the NLoS measurements are less accurate, and more PRS is needed to keep the tracking error low. This also shows that the policy can allocate the PRS adaptively in both space and time, which a fixed allocation cannot achieve.

\subsection{Computational complexity}

\begin{table}[t]
    \centering
    \caption{Runtime comparison for UE tracking and PRS allocation.}
    \label{tab:runtime}
    \footnotesize
    \setlength{\tabcolsep}{3pt}
    \renewcommand{\arraystretch}{0.95}
    \resizebox{\columnwidth}{!}{%
        \begin{tabular}{@{}lccc@{}}
            \toprule
            Method & Tracking (s) & Allocation (s) & Total (s) \\
            \midrule
            JEPA + PPO
            & \textbf{1.66} & \textbf{0.13} & \textbf{1.79} \\
            JEPA + MPC (1-step)
            & \textbf{1.66} & 0.25 & 1.90 \\
            JEPA + MPC (4-step)
            & \textbf{1.67} & 4.52 & 6.18 \\
            Per-BS NN + KF + PPO
            & 3.88 & 0.30 & 4.18 \\
            Per-BS NN + KF + MPC (1-step)
            & 2.95 & 1.26 & 4.22 \\
            MUSIC + EKF + PPO
            & 5.37 & 0.29 & 5.66 \\
            \bottomrule
        \end{tabular}%
    }
\end{table}

Table~\ref{tab:runtime} compares the runtime of the tracking and PRS allocation methods, measured per UE on an NVIDIA GH200 GPU and averaged over the $50$
validation trajectories of $400$ slots each. JEPA + PPO achieves the lowest total runtime, requiring only $1.66$~s for tracking and $0.13$~s for PRS allocation per trajectory, i.e., $4.1$~ms and $0.33$~ms per slot. Compared with the 1-step and 4-step MPC, PPO reduces the allocation runtime by $48\%$ and $97\%$, respectively, since it replaces the online search over candidate actions with a single forward pass of the policy network. Moreover, JEPA-Loc processes the measurements from all BSs in parallel with a shared encoder, which reduces the tracking runtime by $44\%$--$57\%$ compared with the per-BS NN-based approach. Note that the tracking runtime of NN + KF differs between PPO and MPC, since the two policies activate different numbers of BSs in each slot and the NN processes the measurement of each active BS separately. In addition, JEPA + PPO achieves a lower allocation runtime than NN + KF + PPO and MUSIC + EKF + PPO, since it directly uses the compact latent belief state as the policy input, avoiding the additional channel processing required by the baseline policies that operate on raw CFR measurements.

\color{black}
\section{Conclusion}
\label{sec:conclusion}
This paper studied PRS allocation for UE tracking with multiple BSs. To solve it without an explicit mobility model or channel model, we proposed JEPA-Loc. JEPA-Loc learns a JEPA world model that keeps a latent belief state of the UE, decodes the position, and predicts the tracking error. The allocation policy is trained by PPO on trajectories imagined by the world model. Ray-tracing simulations showed that JEPA-Loc tracks the UE more accurately than the baselines, especially when the PRS is narrow or few BSs are measured. A more accurate tracker in turn needs fewer resources to keep the same error, so the gain in tracking directly reduces the PRS cost. The learned policy allocates more PRS to the BSs with LoS paths and spends more PRS when all BSs are in NLoS. In addition, planning over several slots is important when the PRS is scarce, since a measurement also reduces the tracking error in later slots.

Several directions remain for future work. First, this paper considers a single UE. With multiple UEs, the PRS resources of each BS are shared, and the allocation needs to consider all UEs jointly. Second, the world model is trained on ray-tracing data of one area. Its performance on measured data and its transfer to new areas should be studied. Third, the objective in this paper penalizes the average tracking error. Many services require the error to stay below a threshold with a high probability, and such reliability constraints can be included in the policy training.

\bibliographystyle{unsrt}
\bibliography{ref}

\end{document}